\documentclass[11pt,a4paper]{article}

\usepackage[utf8]{inputenc}
\usepackage[T1]{fontenc}
\usepackage[margin=2.5cm]{geometry}
\usepackage{amsmath,amssymb,amsthm}
\usepackage{graphicx}
\usepackage[authoryear,round]{natbib}
\usepackage[colorlinks,citecolor=blue,urlcolor=blue,linkcolor=blue]{hyperref}

\newtheorem{theorem}{Theorem}
\newtheorem{proposition}{Proposition}
\newtheorem{definition}{Definition}
\newtheorem{remark}{Remark}

\newcommand{\E}{\mathbb{E}}
\newcommand{\R}{\mathbb{R}}
\newcommand{\dg}{d_g}
\newcommand{\Dg}{D_g}
\newcommand{\uP}{u_P}
\newcommand{\mP}{m_P}
\newcommand{\HP}{H_P}
\newcommand{\vM}{\operatorname{vM}}
\newcommand{\Var}{\operatorname{Var}}

\newcommand{\safeimg}[2][]{%
  \IfFileExists{#2}{\includegraphics[#1]{#2}}{%
  \IfFileExists{figures/#2}{\includegraphics[#1]{figures/#2}}{%
  \IfFileExists{art/#2}{\includegraphics[#1]{art/#2}}{%
    \fbox{\parbox{0.85\textwidth}{\centering Missing figure \texttt{\detokenize{#2}}}}}}}}

\title{A depth function for cylindrical data}
\author{Giuseppe Pandolfo\\
Department of Economics and Statistics, University of Naples Federico II, Naples, Italy\\
\texttt{giuseppe.pandolfo@unina.it}}
\date{}

\begin{document}
\maketitle

\begin{abstract}
This paper introduces a geodesic distance depth for cylindrical data, that is, observations given by an angular variable and a linear variable. The depth is defined intrinsically on the cylinder, using the product geodesic distance, and satisfies invariance under cylindrical isometries, maximality at the center, monotonicity away from the deepest point, and vanishing at infinity in the linear coordinate. Consistency, asymptotic normality, and a positive breakdown point are established for the empirical depth and its deepest point. Simulations and examples on wind, earthquake, and hurricane data show that the procedure is simple to compute and useful for robust location estimation and classification.
\end{abstract}

\section{Introduction}\label{sec:intro}

Data depth provides a general framework for extending the notions of ordering, centrality, and median from the univariate setting to more complex sample spaces. In the Euclidean case, classical notions such as halfspace depth and simplicial depth have become standard tools for robust location estimation, outlier detection, classification, and nonparametric inference \citep{tukey1975mathematics,liu1990notion,zuo2000}. More recently, the concept of depth has been extended beyond $\R^d$ to accommodate more structured data types, including functional and directional observations \citep{lopez2009,gijbels2017,liu1992,pandolfo2018}.

A particularly important non-Euclidean setting is that of cylindrical data, where an angular variable and a linear variable are jointly observed. Such data arise naturally in a wide range of scientific applications, including wind direction and speed in meteorology, seismic propagation direction and amplitude in geophysics, and circumplex-based measurements in psychology \citep{mardia1978,imoto2019,cremers2020,murphy2025}. From a geometric viewpoint, cylindrical observations lie on the manifold $\mathcal{C}=S^1\times\R$, which combines periodicity in the angular coordinate with unboundedness in the linear one. This mixed structure makes cylindrical data fundamentally different from both purely Euclidean and purely directional data.

Despite the growing relevance of cylindrical data, depth-based methodology for this setting has received no attention. A practical strategy would be to embed the cylinder into $\R^3$ and then apply a standard Euclidean depth in the ambient space. Although convenient, this approach is inherently extrinsic and may fail to respect the intrinsic geometry of the cylinder. In particular, Euclidean constructions do not naturally account for the periodic identification of angular values, may be sensitive to the arbitrary cut at $0\equiv 2\pi$, and can induce distorted notions of centrality when interpreted back on the cylindrical surface. Similar difficulties arise because the geometric objects underlying many classical depths, such as halfspaces or simplices, are defined in the ambient Euclidean space rather than on the manifold itself.

These considerations suggest that a meaningful depth for cylindrical data should be defined intrinsically, that is, directly in terms of the geometry of $\mathcal{C}$. In the present work, this idea is pursued through a geodesic distance construction. More precisely, a depth is defined as a decreasing transformation of an outlyingness functional based on the product geodesic distance on the cylinder. This leads to a simple and interpretable notion of centrality: a point is deep if it is, on average, geodesically close to the underlying distribution, and peripheral if it is geodesically far away. In this sense, the proposed construction naturally incorporates both the circular discrepancy in the angular component and the Euclidean separation in the linear component.

The first goal of the paper is to formalize desirable properties for a depth on cylindrical spaces. Since the cylinder is not a vector space, the usual affine invariance axiom from multivariate depth theory is no longer appropriate. Therefore it is replaced with invariance under cylindrical isometries, namely rotations in the angular coordinate and translations in the linear one. In addition, cylindrical analogues of maximality at center, monotonicity from the deepest point, and vanishing at infinity in the linear component are formulated. These properties provide a natural axiomatic basis for depth on $\mathcal{C}$.

Our second goal is to introduce and study a geodesic distance depth satisfying these intrinsic requirements. Its main structural properties are established along with consistency and asymptotic results for the empirical version. The robustness of the associated deepest point is studied as well. The resulting procedure is computationally simple, geometrically faithful, and directly interpretable in terms of intrinsic proximity on the cylinder.

Finally, the practical usefulness of the proposed depth is investigated through simulations and real-data examples. The simulation studies examine both location estimation and supervised classification under several cylindrical models and contamination schemes. The empirical illustrations involve wind and temperature data, earthquake data, and hurricane data, showing that the proposed methodology can be effectively used in diverse applied settings where cylindrical structure is essential.

The remainder of the paper is organized as follows. Section~\ref{sec:desiderata} introduces the geometric setting and the desiderata for cylindrical depth functions. Section~\ref{sec:depth} defines the proposed geodesic distance depth and develops its theoretical properties, illustrated in Section~\ref{sec:illustrations}. Asymptotic and robustness properties are discussed in Section~\ref{sec:asymptotics}. Section~\ref{sec:applications} presents simulation experiments, while real-data applications are offered in Section~\ref{sec:realdata}. Concluding remarks and directions for future research are given in Section~\ref{sec:discussion}.

\section{Depth for cylindrical data: from Euclidean axioms to intrinsic desiderata}\label{sec:desiderata}

The notion of depth was first considered for multivariate data to generalize order statistics, ranks, and medians to higher dimensions. More in detail, a statistical depth aims at providing a center-outward ordering of points with respect to a distribution $P$ on $\R^d$. A depth is a mapping $D(\cdot;P):\R^d\to[0,1]$ such that larger values indicate more central points and smaller values indicate more outlying points.

Many depth definitions for multivariate data can be found in the literature. \cite{zuo2000} introduced and studied the desirable properties a depth should satisfy, i.e.: (i) invariance under affine transformations, (ii) maximality at a notion of center, (iii) monotonicity of depth as one moves away from deepest points, and (iv) vanishing of depth at infinity. These desiderata match the geometry of $\R^d$: affine maps preserve the class of Euclidean convex sets and linear structure, and ``going to infinity'' is an unambiguous concept in every direction. Many classical depths fit naturally into this setting because they are built from Euclidean objects such as halfspaces and simplices.

When considering cylindrical data, the sample space is not a vector space, hence there is no canonical affine structure. For this reason, the Euclidean axiom ``affine invariance'' does not even have a natural meaning on $\mathcal{C}$. A possible workaround is to embed the cylinder in Euclidean space, e.g.\ $(\theta,h)\mapsto(\cos\theta,\sin\theta,h)\in\R^3$, and then apply a Euclidean depth in the ambient space. However, this produces an extrinsic notion of centrality: halfspaces/simplices in $\R^3$ are not intrinsic subsets of the cylindrical surface, and the resulting depth may depend on geometric artifacts of the embedding. Moreover, any representation of angles as real numbers in $[0,2\pi)$ introduces an arbitrary cut at $0\equiv2\pi$; a depth that is sensitive to that cut is not desirable.

These observations suggest that a ``depth for cylindrical data'' should be formulated intrinsically, i.e.\ in terms of the natural geometry of $\mathcal{C}$, and its invariance requirements should be stated with respect to the natural symmetries of the cylinder.

\subsection{Desirable properties of a cylindrical depth}\label{sec:properties}

Let $P$ be a probability distribution on $\mathcal{C}$. We call $D(\cdot;P):\mathcal{C}\to[0,1]$ a cylindrical depth if it provides a center-outward ordering on $\mathcal{C}$ and satisfies the following properties.

\medskip
\noindent\textit{(P1) Cylindrical isometry invariance.} Let $Z\sim P$ be a random element on $\mathcal{C}$ and let $T:\mathcal{C}\to\mathcal{C}$ be a cylindrical isometry (e.g.\ a rotation in $\theta$ and/or a translation in $h$). Define $P_T$ as the distribution of the transformed variable $T(Z)$, that is, the probability law of $T(Z)$. Equivalently, for every Borel set $B\subseteq\mathcal{C}$,
\[
P_T(B):=P\bigl(T(Z)\in B\bigr).
\]
We require the depth to satisfy
\[
D\bigl(T(z);P_T\bigr)=D(z;P)\qquad\forall z\in\mathcal{C}.
\]
This is the intrinsic analogue of affine invariance in $\R^d$, and it encodes independence from arbitrary coordinate choices (angular and vertical origins).

\medskip
\noindent\textit{(P2) Maximality at an intrinsic center.} Assume that the distribution $P$ on $\mathcal{C}$ admits a well-defined notion of center $\mP\in\mathcal{C}$, for instance as a (unique) point of symmetry with respect to a chosen notion of symmetry on $\mathcal{C}$. Then the depth should attain its maximum at $\mP$:
\[
D(\mP;P)=\sup_{z\in\mathcal{C}}D(z;P).
\]
On a general metric space, a natural candidate is a Fr\'echet-type center, defined as a minimizer of a dispersion functional built from the intrinsic distance. In particular, if one uses expected intrinsic distance (or its square), then deepest points coincide with intrinsic medians (or means), whenever these exist.

\medskip
\noindent\textit{(P3) Monotonicity along intrinsic rays.} Let $M_P:=\operatorname{argmax}_{z\in\mathcal{C}}D(z;P)$ be the (possibly non-unique) set of deepest points. Fix any $m\in M_P$ and any $z\in\mathcal{C}$. Let $\gamma_{m\to z}:[0,1]\to\mathcal{C}$ be a geodesic segment with $\gamma_{m\to z}(0)=m$ and $\gamma_{m\to z}(1)=z$. Then the map $t\mapsto D(\gamma_{m\to z}(t);P)$ is non-increasing on $[0,1]$.

\medskip
\noindent\textit{(P4) Vanishing at infinity in the linear component.} For each fixed $\theta$, the depth of $(\theta,h)$ tends to $0$ as $|h|\to\infty$, under mild integrability assumptions on $P$ (e.g.\ $\E|H|<\infty$):
\[
\lim_{|h|\to\infty}D\bigl((\theta,h);P\bigr)=0.
\]
More generally, $D(z_n;P)\to0$ for any sequence $z_n=(\theta_n,h_n)\in\mathcal{C}$ such that $|h_n|\to\infty$. In addition, since cylindrical data are periodic, it would be desirable (not strictly necessary) to satisfy continuity in $\theta$ and insensitivity to the arbitrary cut at $0\equiv2\pi$. Practically, this means that if one perturbs $\theta$ slightly (including across the cut), depth should change slightly as well (this is typically ensured automatically when the depth is built from an intrinsic, continuous metric on $S^1\times\R$).

\medskip
\noindent\textit{(P5) Upper semicontinuity.} For any fixed distribution $P$ on $\mathcal{C}$, the mapping $z\mapsto D(z;P)$ is upper semicontinuous, i.e.\ for every $z\in\mathcal{C}$,
\[
\limsup_{z_n\to z}D(z_n;P)\le D(z;P).
\]
Equivalently, all upper level sets $\{z\in\mathcal{C}:D(z;P)\ge\alpha\}$ are closed for every $\alpha\in(0,1]$.

\section{A geodesic distance depth on the cylinder}\label{sec:depth}

To make the properties defined in Section~\ref{sec:properties} operational, the intrinsic geometry needs to be specified. To this end, following the Type B depth construction of \cite{zuo2000}, where a statistical depth is obtained as a decreasing transformation of an outlyingness functional, a natural choice is to use an unbounded and non-negative geodesic distance that can be obtained by combining the circular discrepancy on $S^1$ with the Euclidean distance on $\R$. For $\theta_1,\theta_2\in[0,2\pi)$, define
\[
\Delta(\theta_1,\theta_2)=\min\{|\theta_1-\theta_2|,\,2\pi-|\theta_1-\theta_2|\},
\]
and then define the product geodesic distance
\[
\dg\bigl((\theta_1,h_1),(\theta_2,h_2)\bigr)=\bigl(\Delta(\theta_1,\theta_2)^2+(h_1-h_2)^2\bigr)^{1/2}.
\]
This metric is continuous across the angular cut and invariant under cylinder isometries (rotations in $\theta$ and translations in $h$).

\begin{definition}[Geodesic distance depth]\label{def:depth}
Let $P$ be a probability measure on $\mathcal{C}$, and let $X\sim P$. Assume $\E[\dg(z_0,X)]<\infty$ for some $z_0\in\mathcal{C}$ (hence for all $z\in\mathcal{C}$ by the triangle inequality). Define the outlyingness functional
\[
\uP(z):=\E[\dg(z,X)],\qquad z\in\mathcal{C}.
\]
Let $\psi:[0,\infty)\to(0,1]$ be continuous and strictly decreasing, with $\psi(0)=1$ and $\lim_{u\to\infty}\psi(u)=0$. The geodesic distance depth is defined by
\[
\Dg(z;P):=\psi\bigl(\uP(z)\bigr),\qquad z\in\mathcal{C}.
\]
\end{definition}

Throughout, we use the canonical link $\psi(u)=1/(1+u)$, although any such $\psi$ yields the same depth ordering. Given an i.i.d.\ sample $X_1,\dots,X_n\sim P$, the sample geodesic distance depth is
\[
D_{g,n}(z) = \frac{1}{1 + \frac{1}{n} \sum_{i=1}^{n} d_{g}(z,X_i)}.
\]
\begin{remark}
Since $\psi$ is strictly decreasing, maximizing $\Dg(\cdot;P)$ is equivalent to minimizing $\uP(\cdot)$. Hence, the deepest point coincides with the (population) Fr\'echet median. Analogously, the deepest point under $D_{g,n}$ coincides with the sample Fr\'echet median. Uniqueness is typical for generic distributions. Multiple deepest points may occur under antipodal rotational invariant distributions, i.e.\ $P(\theta,h)=P(\theta+\pi,h)$, or equal-mass symmetric mixtures.
\end{remark}

\medskip
\noindent\textit{Computation of the geodesic distance depth.} The geodesic distance depth requires computing $u_{P_n}(z)=\frac1n\sum_{i=1}^n\dg(z,Z_i)$ for each evaluation point $z$, hence $O(n)$ geodesic distance computations, yielding $O(nq)$ complexity for $q$ grid points.

\subsection{Structural properties}\label{sec:structural}

In this section, the structural properties of the geodesic distance depth $\Dg$ are derived, starting from the desirable properties defined in Section~\ref{sec:properties} under the following assumptions:
\begin{enumerate}
\item[(A1)] $P$ admits a finite first moment: $\E_P[\dg(z_0,Z)]<\infty$ for some $z_0\in\mathcal{C}$ (hence for all $z$ by the triangle inequality);
\item[(A2)] finite linear moment: $\E_P[|H|]<\infty$;
\item[(A3)] $\psi:[0,\infty)\to(0,1]$ is continuous, strictly decreasing, with $\psi(0)=1$ and $\lim_{u\to\infty}\psi(u)=0$.
\end{enumerate}

\begin{theorem}[Isometry invariance]\label{thm:isometry}
Let $T:\mathcal{C}\to\mathcal{C}$ be a cylinder isometry, i.e.\ $\dg(Tz_1,Tz_2)=\dg(z_1,z_2)$ for all $z_1,z_2\in\mathcal{C}$. Let $P_T$ be the distribution of $T(Z)$ where $Z\sim P$. Then $\Dg(Tz;P_T)=\Dg(z;P)$ for all $z\in\mathcal{C}$.
\end{theorem}
\begin{proof}
By isometry, $\dg(Tz,TZ)=\dg(z,Z)$ a.s. Hence
\[
u_{P_T}(Tz)=\E_{P_T}[\dg(Tz,TZ)]=\E_P[\dg(z,Z)]=\uP(z).
\]
Since $\psi$ is one-to-one, $\Dg(Tz;P_T)=\psi(u_{P_T}(Tz))=\psi(\uP(z))=\Dg(z;P)$.
\end{proof}

\begin{theorem}[Maximality at center]\label{thm:maximality}
Assume that the outlyingness functional $\uP(z)=\E[\dg(z,Z)]$, $z\in\mathcal{C}$, admits a unique minimizer $\mP\in\mathcal{C}$. Then $\mP$ is the unique deepest point, that is, $\Dg(\mP;P)=\sup_{z\in\mathcal{C}}\Dg(z;P)$, and, moreover, $\Dg(\mP;P)>\Dg(z;P)$ for all $z\neq\mP$.
\end{theorem}
\begin{proof}
By assumption, $\mP$ is the unique minimizer of $\uP$, so $\uP(\mP)<\uP(z)$ for all $z\neq\mP$. Since $\psi$ is strictly decreasing, it follows that
\[
\Dg(\mP;P)=\psi\bigl(\uP(\mP)\bigr)>\psi\bigl(\uP(z)\bigr)=\Dg(z;P)\qquad\text{for all }z\neq\mP.
\]
Hence $\mP$ uniquely maximizes $\Dg(\cdot;P)$ over $\mathcal{C}$, and therefore $\Dg(\mP;P)=\sup_{z\in\mathcal{C}}\Dg(z;P)$.
\end{proof}

\begin{theorem}[Monotonicity from the deepest point]\label{thm:monotonicity}
Assume that $\uP$ admits a unique minimizer $\mP\in\mathcal{C}$. Assume moreover that, for every $z\in\mathcal{C}$ and every minimizing geodesic $\gamma:[0,1]\to\mathcal{C}$ such that $\gamma(0)=\mP$, $\gamma(1)=z$, the map $t\mapsto\uP(\gamma(t))$ is convex on $[0,1]$. Then $t\mapsto\Dg(\gamma(t);P)$ is non-increasing on $[0,1]$.
\end{theorem}
\begin{proof}
Fix $z\in\mathcal{C}$ and let $\gamma:[0,1]\to\mathcal{C}$ be a minimizing geodesic such that $\gamma(0)=\mP$ and $\gamma(1)=z$. Define $\phi(t):=\uP(\gamma(t))$, $t\in[0,1]$. By assumption, $\phi$ is convex on $[0,1]$. Since $\mP$ is the global minimizer of $\uP$, we have $\phi(0)=\uP(\mP)\le\uP(\gamma(t))=\phi(t)$ for all $t\in[0,1]$. Hence $\phi$ attains its minimum at the left endpoint $t=0$. A convex function on an interval that attains its minimum at the left endpoint is non-decreasing. Therefore, $t\mapsto\phi(t)$ is non-decreasing on $[0,1]$. Since $\psi$ is strictly decreasing, $\Dg(\gamma(t);P)=\psi(\phi(t))$ is non-increasing on $[0,1]$.
\end{proof}

\begin{theorem}[Vanishing at infinity]\label{thm:infinity}
Assume (A1)--(A3). For any sequence $z_n=(\theta_n,h_n)\in\mathcal{C}$ such that $|h_n|\to\infty$, $\Dg(z_n;P)\to0$.
\end{theorem}
\begin{proof}
For $Z=(\Theta,H)$, $\dg((\theta,h),Z)\ge|h-H|$ by projection onto the linear component. Hence
\[
\uP((\theta,h))=\E[\dg((\theta,h),Z)]\ge\E|h-H|\ge|h|-\E|H|.
\]
By (A2), $\E|H|<\infty$, so $\uP((\theta,h))\to\infty$ as $|h|\to\infty$. Since $\psi(u)\to0$ as $u\to\infty$, it follows that $\Dg((\theta,h);P)=\psi(\uP((\theta,h)))\to0$.
\end{proof}

\begin{theorem}[Continuity]\label{thm:continuity}
The mapping $z\mapsto\Dg(z;P)$ is continuous on $\mathcal{C}$.
\end{theorem}
\begin{proof}
The metric $\dg$ is continuous, so $z\mapsto\dg(z,w)$ is continuous for each $w$. Hence $\uP(z)=\E[\dg(z,Z)]$ is continuous (by dominated convergence, assuming $\E[\dg(z_0,Z)]<\infty$). Since $\psi$ is continuous, $\Dg=\psi\circ\uP$ is continuous, hence upper semicontinuous.
\end{proof}

\begin{theorem}[Pointwise continuity with respect to weak convergence]\label{thm:weak}
Assume (A1)--(A3). Let $(P_n)$ be a sequence of probability measures on $\mathcal{C}$ such that $P_n\Rightarrow P$ weakly. Assume moreover that the linear components are uniformly integrable, that is,
\[
\lim_{L\to\infty}\sup_n\int_{\{|h|>L\}}|h|\,dP_n(\theta,h)=0.
\]
Then, for every fixed $z\in\mathcal{C}$, $\Dg(z;P_n)\to\Dg(z;P)$.
\end{theorem}
\begin{proof}
Fix $z=(\theta_0,h_0)\in\mathcal{C}$ and define $f_z(\theta,h):=\dg(z,(\theta,h))$. Since $\dg$ is continuous on $\mathcal{C}\times\mathcal{C}$, the map $f_z$ is continuous on $\mathcal{C}$. Moreover, for every $(\theta,h)\in\mathcal{C}$,
\[
f_z(\theta,h)=\sqrt{\Delta(\theta,\theta_0)^2+(h-h_0)^2}\le\Delta(\theta,\theta_0)+|h-h_0|\le\pi+|h|+|h_0|.
\]
Hence $f_z$ has at most linear growth in the linear component.

By weak convergence, for every bounded continuous function $g$ on $\mathcal{C}$, $\int g\,dP_n\to\int g\,dP$. To handle the unbounded function $f_z$, fix $L>0$ and consider the truncation $f_z^{(L)}(\theta,h):=f_z(\theta,h)\wedge L$. Then $f_z^{(L)}$ is bounded and continuous, so $\int f_z^{(L)}\,dP_n\to\int f_z^{(L)}\,dP$. It remains to control the tails. Using the growth bound above, there exists a constant $c_z>0$ such that $f_z(\theta,h)\le c_z+|h|$ for all $(\theta,h)\in\mathcal{C}$. Therefore,
\[
\sup_n\int f_z(\theta,h)\,\mathbf 1_{\{f_z(\theta,h)>L\}}\,dP_n(\theta,h)\to0\qquad\text{as }L\to\infty,
\]
by the uniform integrability of the linear component; the same also holds for $P$. It follows that $\int f_z\,dP_n\to\int f_z\,dP$. That is, $u_{P_n}(z)\to\uP(z)$. Finally, since $\psi$ is continuous by (A3), $\Dg(z;P_n)=\psi(u_{P_n}(z))\to\psi(\uP(z))=\Dg(z;P)$.
\end{proof}

\subsection{Depth regions induced by the geodesic distance depth}\label{sec:regions}

Classical depth functions in $\R^d$ induce nested depth regions that provide nonparametric descriptions of data centrality and dispersion. For cylindrical data, however, the intrinsic manifold geometry must be respected. Here, the depth regions induced by the geodesic distance depth $\Dg$ are studied, with particular emphasis on their local behavior around the deepest point. The upper level sets
\[
D_{g,\alpha}(P):=\{z\in\mathcal{C}:\Dg(z;P)\ge\alpha\}
\]
inherit basic structural properties from the continuity and monotonicity of $\Dg$. In particular, under local smoothness assumptions on the outlyingness functional $\uP$, these regions have a local quadratic structure around the unique deepest point $\mP$. More precisely, if $\uP$ is twice continuously differentiable in a neighborhood of $\mP$ and its Hessian $\HP:=\nabla^2\uP(\mP)$ is positive definite, then sufficiently high depth regions are locally ellipsoidal in local coordinates around $\mP$. Globally, the sets $D_{g,\alpha}(P)$ are closed and nested.

\begin{remark}
The matrix $\HP=\nabla^2\uP(\mP)$ describes the local curvature of the outlyingness functional around the deepest point. Accordingly, it determines the second-order local geometry of the associated depth regions in local coordinates.
\end{remark}

\begin{proposition}[Local quadratic structure of depth regions]\label{prop:regions}
Let $D_{g,\alpha}(P):=\{z\in\mathcal{C}:\Dg(z;P)\ge\alpha\}$, $0<\alpha\le1$. Assume that:
\begin{enumerate}
\item[(i)] $\uP$ is twice continuously differentiable on a neighborhood $U$ of $\mP$;
\item[(ii)] $\mP\in\mathcal{C}$ is the unique minimizer of $\uP$;
\item[(iii)] the Hessian $\HP:=\nabla^2\uP(\mP)$ is positive definite.
\end{enumerate}
Then the following hold.
\begin{enumerate}
\item[(a)] For $z\to\mP$ in local coordinates,
\[
\uP(z)=\uP(\mP)+\tfrac12(z-\mP)^\top\HP(z-\mP)+o\bigl(\|z-\mP\|^2\bigr).
\]
\item[(b)] Let $\alpha<\Dg(\mP;P)$ and define $c_\alpha:=2\bigl(\psi^{-1}(\alpha)-\uP(\mP)\bigr)$. Then, for $\alpha$ sufficiently close to $\Dg(\mP;P)$ and $z$ sufficiently close to $\mP$,
\[
z\in D_{g,\alpha}(P)\iff(z-\mP)^\top\HP(z-\mP)\le c_\alpha+o\bigl(\|z-\mP\|^2\bigr).
\]
In particular, the depth regions are locally ellipsoidal to second order around $\mP$.
\item[(c)] For every $\alpha\in(0,1]$, the set $D_{g,\alpha}(P)$ is closed; moreover, if $0<\alpha_1\le\alpha_2\le1$, then $D_{g,\alpha_2}(P)\subseteq D_{g,\alpha_1}(P)$.
\end{enumerate}
\end{proposition}
\begin{proof}
Since $\mP$ is the unique minimizer of $\uP$ and $\uP$ is $C^2$ on a neighborhood of $\mP$, we have $\nabla\uP(\mP)=0$. Therefore, the second-order Taylor expansion of $\uP$ at $\mP$ yields
\[
\uP(z)=\uP(\mP)+\tfrac12(z-\mP)^\top\HP(z-\mP)+o\bigl(\|z-\mP\|^2\bigr),\qquad z\to\mP,
\]
which proves part (a).

For part (b), note that $\psi$ is strictly decreasing, hence $\Dg(z;P)\ge\alpha\iff\uP(z)\le\psi^{-1}(\alpha)$. Substituting the expansion in part (a), we obtain
\[
\uP(\mP)+\tfrac12(z-\mP)^\top\HP(z-\mP)+o\bigl(\|z-\mP\|^2\bigr)\le\psi^{-1}(\alpha),
\]
which is equivalent to
\[
(z-\mP)^\top\HP(z-\mP)\le2\bigl(\psi^{-1}(\alpha)-\uP(\mP)\bigr)+o\bigl(\|z-\mP\|^2\bigr).
\]
This proves the claimed local quadratic form of the depth regions. Since $\HP$ is positive definite, the corresponding quadratic form defines ellipsoidal level sets in local coordinates.

Finally, part (c) follows from the continuity of $\uP$ and $\psi$, which implies continuity of $\Dg(\cdot;P)$, and from the fact that $\psi$ is strictly decreasing. Hence each upper level set $D_{g,\alpha}(P)$ is closed, and larger depth thresholds produce smaller level sets.
\end{proof}

\section{Illustrations}\label{sec:illustrations}

\begin{figure}
\centering
\safeimg[width=0.95\textwidth]{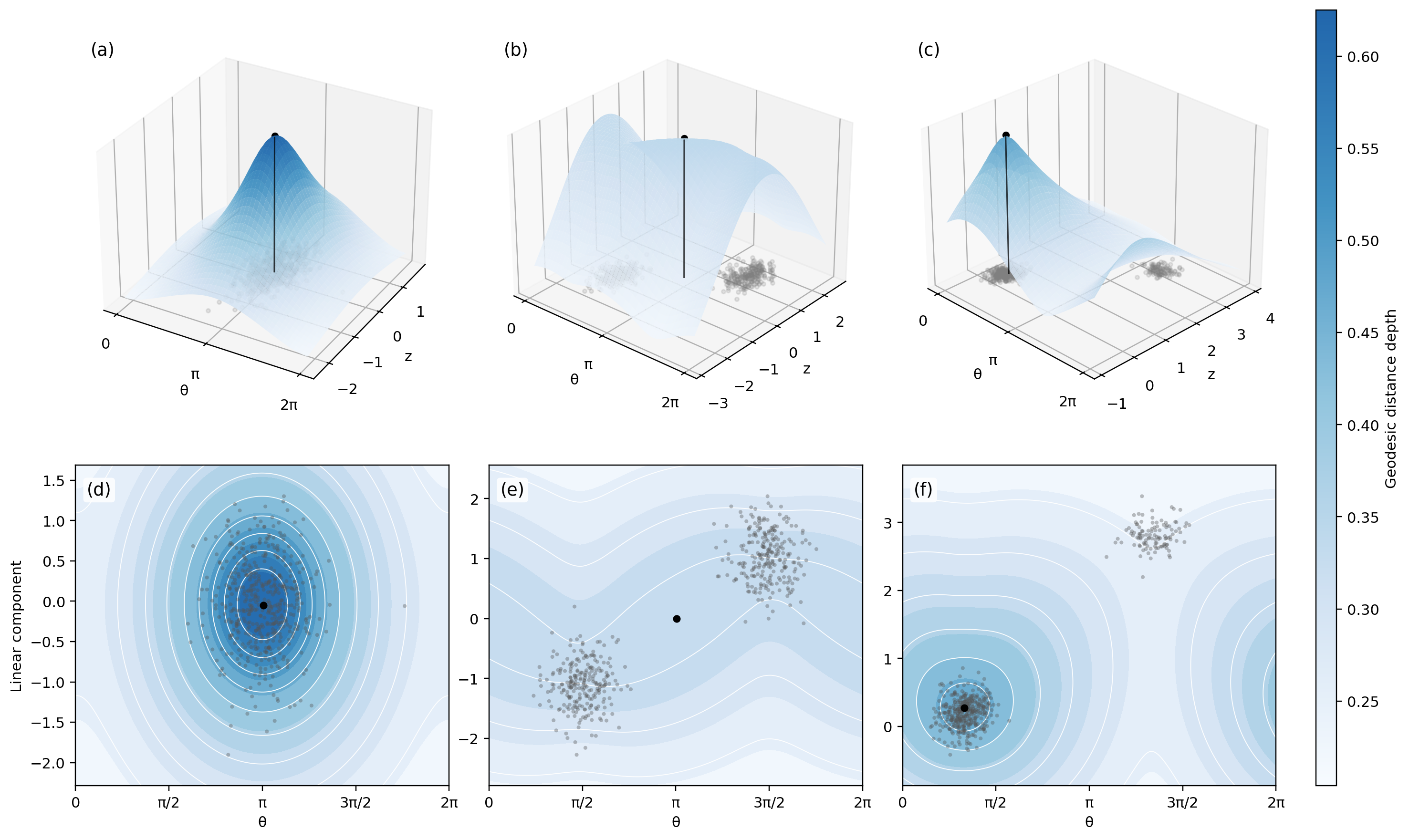}
\caption{Plots of the geodesic distance depth on the cylinder for three empirical distributions. The top row shows the depth surfaces and the bottom row the corresponding contour plots for the unimodal, symmetric bimodal, and asymmetric bimodal settings. Depth values were computed on a regular grid; gray points represent the sample observations, black points the empirical deepest points, and a common color scale is shared by all panels.}
\label{fig:illustrations}
\end{figure}

This short section illustrates the theoretical results of the previous section for three empirical distributions on the unit cylinder associated with a random sample of size $n=500$. More specifically, the following distributions were considered:
\begin{itemize}
\item a unimodal distribution, where the circular component was generated from a von Mises distribution centered at $\pi$ with concentration parameter $\kappa=6$, and the linear component was generated from a Gaussian distribution with mean $0$ and standard deviation $0.5$;
\item a symmetric bimodal distribution given by an equal-weight mixture of two components. The circular coordinate was generated from a mixture of two von Mises distributions centered at $\pi/2$ and $3\pi/2$, both with concentration parameter $\kappa=10$, while the linear coordinate was generated from a mixture of two Gaussian distributions with means $-1.1$ and $1.1$ and common standard deviation $0.40$;
\item an asymmetric bimodal distribution given by a two-component mixture with unequal weights. More precisely, $3/4$ of the observations were generated from a component with circular center $\pi/3$, concentration parameter $\kappa=22$, linear mean $0.2$, and linear standard deviation $0.20$, whereas the remaining $1/4$ were generated from a second component with circular center $4\pi/3$, concentration parameter $\kappa=14$, linear mean $2.8$, and linear standard deviation $0.18$.
\end{itemize}
Figure~\ref{fig:illustrations} depicts the empirical behavior of the proposed depth under these three different cylindrical configurations.

In the unimodal case, the depth surface exhibits a single dominant peak and the associated contour representation is consistent with a monotone decrease of the depth away from the deepest point (black point), thereby illustrating the expected center-outward behavior. Moreover, the contour plots naturally visualize nested upper level sets of the depth. In the bimodal settings, the plots show that the depth is unimodal, hence fail to capture the bimodality of the distribution, which is not a problem since depths are not density measures but rather centrality measures.

\section{Asymptotic and robustness properties}\label{sec:asymptotics}

In this section, asymptotic results for the geodesic distance depth introduced in Definition~\ref{def:depth} and for the corresponding deepest point are presented, as well as a robustness result regarding the breakdown point of the latter.

\begin{proposition}[Consistency of the empirical deepest point]\label{prop:consistency}
Assume (A1)--(A3). Let $u_{P_n}(z):=\frac1n\sum_{i=1}^n\dg(z,Z_i)$ and $D_{g,n}(z):=\psi(u_{P_n}(z))$, $z\in\mathcal{C}$. Assume moreover that:
\begin{enumerate}
\item[(i)] for every compact set $K\subset\mathcal{C}$, $\sup_{z\in K}|u_{P_n}(z)-\uP(z)|\xrightarrow{\ P\ }0$;
\item[(ii)] $\uP$ admits a unique minimizer $\mP\in\mathcal{C}$.
\end{enumerate}
Let $\widehat m_n$ be any measurable selection such that $\widehat m_n\in\arg\min_{z\in\mathcal{C}}u_{P_n}(z)=\arg\max_{z\in\mathcal{C}}D_{g,n}(z)$. Then $\widehat m_n\xrightarrow{\ P\ }\mP$.
\end{proposition}
\begin{proof}
Since $\dg((\theta,h),(\Theta,H))\ge|h-H|$, we have, for every $(\theta,h)\in\mathcal{C}$,
\[
\uP(\theta,h)=\E\bigl[\dg((\theta,h),Z)\bigr]\ge\E|h-H|\ge|h|-\E|H|.
\]
Hence $\uP(\theta,h)\to\infty$ as $|h|\to\infty$. Since $\mP$ is the unique minimizer of $\uP$, there exist $R>0$ and $\eta>0$ such that, with $K_R:=S^1\times[-R,R]$, one has $\uP(z)\ge\uP(\mP)+3\eta$ for all $z\notin K_R$. Fix any open neighborhood $U$ of $\mP$. Since $\uP$ is continuous on the compact set $K_R$ and $\mP$ is its unique minimizer, possibly increasing $R$ and decreasing $\eta$, we may also assume that $\inf_{z\in K_R\setminus U}\uP(z)\ge\uP(\mP)+3\eta$. Now define the events
\[
A_n:=\Bigl\{\frac1n\sum_{i=1}^n|H_i|\le\E|H|+1\Bigr\},\qquad
B_n:=\Bigl\{\sup_{z\in K_R}|u_{P_n}(z)-\uP(z)|\le\eta\Bigr\}.
\]
By the law of large numbers and assumption (i), $\mathbb P(A_n\cap B_n)\to1$.

On the event $A_n$, for every $z=(\theta,h)\notin K_R$,
\[
u_{P_n}(z)=\frac1n\sum_{i=1}^n\dg(z,Z_i)\ge\frac1n\sum_{i=1}^n|h-H_i|\ge|h|-\frac1n\sum_{i=1}^n|H_i|.
\]
Choosing $R$ large enough, we obtain on $A_n$ that $u_{P_n}(z)\ge\uP(\mP)+2\eta$ for all $z\notin K_R$. On the event $B_n$, $u_{P_n}(\mP)\le\uP(\mP)+\eta$. Therefore, on $A_n\cap B_n$, $u_{P_n}(z)>u_{P_n}(\mP)$ for all $z\notin K_R$, so every empirical minimizer $\widehat m_n$ belongs to $K_R$. Still on $A_n\cap B_n$, if $z\in K_R\setminus U$, then $u_{P_n}(z)\ge\uP(z)-\eta\ge\uP(\mP)+2\eta$, whereas $u_{P_n}(\mP)\le\uP(\mP)+\eta$. Hence $u_{P_n}(z)>u_{P_n}(\mP)$ for all $z\in K_R\setminus U$. Thus every empirical minimizer $\widehat m_n$ must belong to $U$. We have shown that, for every open neighborhood $U$ of $\mP$, $\mathbb P(\widehat m_n\in U)\to1$, which proves that $\widehat m_n\xrightarrow{\ P\ }\mP$.
\end{proof}

\begin{theorem}[Asymptotic normality of the sample depth]\label{thm:normality}
Let $z\in\mathcal{C}$ be fixed, and let $u_{P_n}(z)=\frac1n\sum_{i=1}^n\dg(z,Z_i)$, $D_{g,n}(z)=\psi(u_{P_n}(z))$, where $Z_1,\dots,Z_n$ are i.i.d.\ with distribution $P$. Assume that $\E[\dg(z,Z)^2]<\infty$ and that $\psi$ is differentiable at $\uP(z)=\E[\dg(z,Z)]$. Then
\[
\sqrt n\bigl(D_{g,n}(z)-\Dg(z;P)\bigr)\xrightarrow{\ d\ }N\Bigl(0,\,[\psi'(\uP(z))]^2\Var(\dg(z,Z))\Bigr).
\]
\end{theorem}
\begin{proof}
For fixed $z\in\mathcal{C}$, the random variables $\dg(z,Z_1),\dots,\dg(z,Z_n)$ are i.i.d.\ with finite variance by assumption. Hence, by the classical central limit theorem,
\[
\sqrt n\bigl(u_{P_n}(z)-\uP(z)\bigr)\xrightarrow{\ d\ }N\bigl(0,\Var(\dg(z,Z))\bigr).
\]
Since $D_{g,n}(z)=\psi(u_{P_n}(z))$ and $\psi$ is differentiable at $\uP(z)$, the delta method \citep{vandervaart1998} yields the stated result.
\end{proof}

Under the assumptions of Theorem~\ref{thm:normality}, if $\psi(u)=1/(1+u)$, then
\[
\sqrt n\bigl(D_{g,n}(z)-\Dg(z;P)\bigr)\xrightarrow{\ d\ }N\Bigl(0,\frac{\Var(\dg(z,Z))}{(1+\uP(z))^4}\Bigr).
\]

\subsection{Breakdown point}\label{sec:breakdown}

The breakdown point quantifies the smallest fraction of contaminated observations that can drive an estimator arbitrarily far from the true value, and is one of the standard measures of global robustness \citep{hampel1986}. Following \cite{genton2003}, we define the asymptotic breakdown point of $\widehat m_n$ as the large-sample limit of the finite-sample breakdown point, whenever the limit exists. On the cylinder the geodesic distance is unbounded because of the linear component. Hence the classical breakdown-point interpretation remains meaningful in the present setting.

\begin{theorem}[Asymptotic breakdown point]\label{thm:breakdown}
Let $\widehat m_n\in\operatorname{argmax}_{z\in\mathcal{C}}D_{g,n}(z)$ be any empirical deepest point. Equivalently, since $\psi$ is strictly decreasing, $\widehat m_n\in\operatorname{argmin}_{z\in\mathcal{C}}u_{P_n}(z)$, so that $\widehat m_n$ is a sample geodesic median. Assume that the finite-sample breakdown point of $\widehat m_n$ is
\[
\varepsilon^*_n(\widehat m_n)=\frac{\lfloor(n+1)/2\rfloor}{n}.
\]
Then the asymptotic breakdown point of $\widehat m_n$ is $\varepsilon^*(\widehat m)=1/2$.
\end{theorem}
\begin{proof}
Since $\psi$ is strictly decreasing, maximizing $D_{g,n}$ is equivalent to minimizing $u_{P_n}$. Hence every empirical deepest point is a sample geodesic median. By assumption, $\varepsilon_n^*(\widehat m_n)=\lfloor(n+1)/2\rfloor/n$. Therefore,
\[
\varepsilon^*(\widehat m):=\lim_{n\to\infty}\varepsilon^*_n(\widehat m_n)=\lim_{n\to\infty}\frac{\lfloor(n+1)/2\rfloor}{n}=\frac12.
\]
\end{proof}

\section{Applications}\label{sec:applications}

Here two applications are presented, which are related to location estimation and supervised classification.

\subsection{Location estimation}\label{sec:location}

Depth functions find applications in robust statistics, with the deepest point considered as a robust location estimator. For this reason, a simulation study was conducted to investigate the efficiency and robustness properties of the deepest points associated with the proposed distance-based depth.

The same unimodal baseline cylindrical model used in the illustration section is adopted, i.e.\ the angular component is sampled from a von Mises distribution centered at $\pi$, while the linear component is sampled from a Gaussian distribution with mean $0$. To assess the effect of concentration and dispersion on the finite-sample behavior of the proposed depth, $\kappa\in\{2,6,12\}$ and $\sigma\in\{0.25,0.50,1.00\}$, together with sample sizes $n\in\{50,100,250\}$ were considered. For each combination $R=500$ independent samples were generated. For the empirical deepest point estimator $\widehat m_n$ of $\mP$ this leads to estimates $\widehat m_{n1},\dots,\widehat m_{nR}$. As performance criterion, the geodesic error is used,
\[
\mathrm{GE}_r(n,\kappa,\sigma)=\dg(\widehat m_{nr},\mP),\qquad r=1,\dots,R.
\]
The resulting mean geodesic errors are given by $\mathrm{MGE}=(1/R)\sum_{r=1}^R\mathrm{GE}_r$. This way the accuracy of the proposed depth-based location estimator is assessed in an intrinsic way.

\begin{figure}
\centering
\safeimg[width=0.95\textwidth]{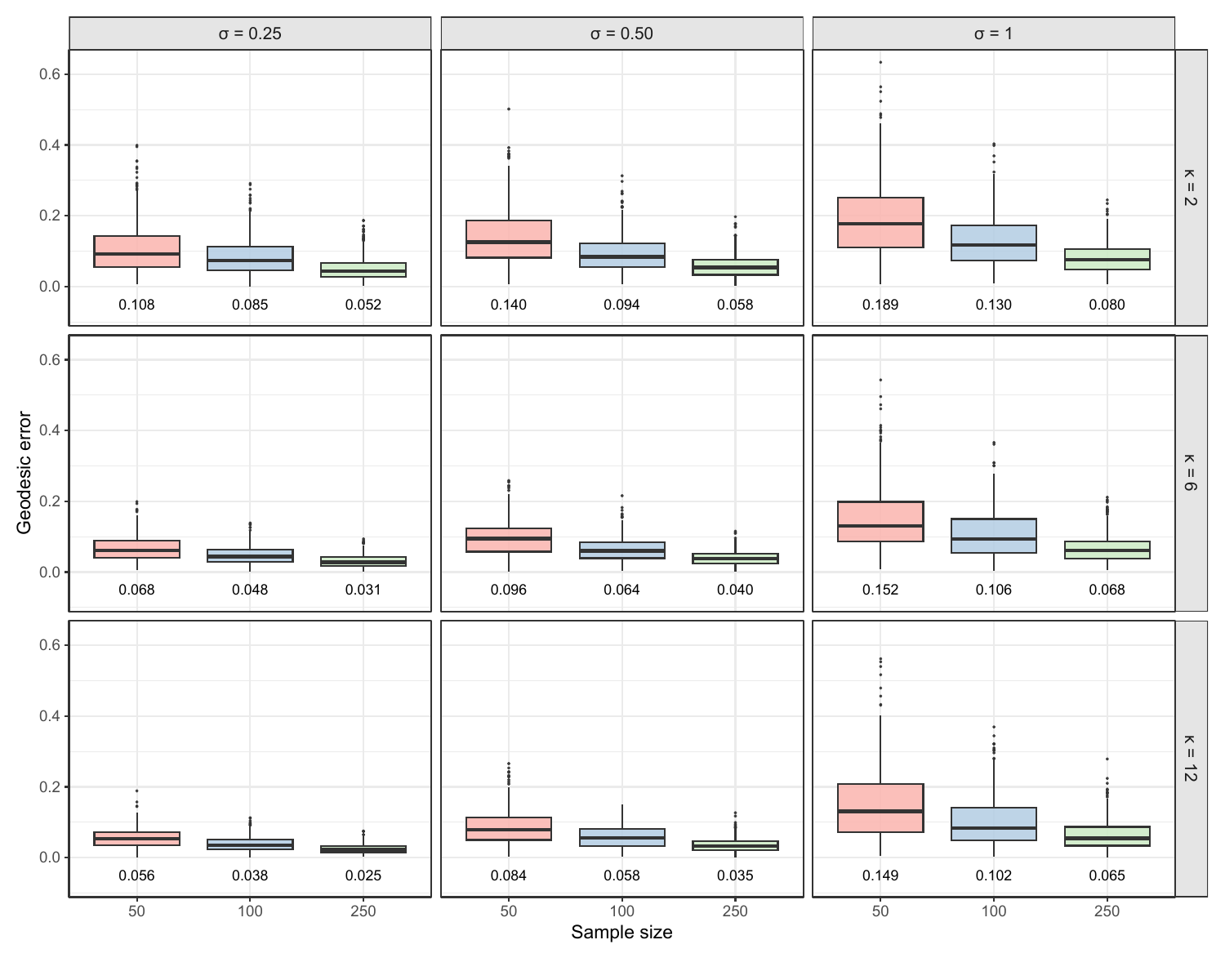}
\caption{Boxplots of the geodesic error $\dg(\widehat m_{nr},\mP)$ across Monte Carlo replications for the empirical deepest point under unimodal cylindrical models. The angular component follows a von Mises distribution centered at $\pi$, whereas the linear component follows a Gaussian distribution centered at $0$. Panels correspond to different combinations of the concentration parameter $\kappa$ and the standard deviation $\sigma$, while boxplots within each panel refer to sample sizes $n=50,100,250$. Below each boxplot the mean geodesic error is reported.}
\label{fig:location}
\end{figure}

Boxplots of the resulting errors are depicted in Figure~\ref{fig:location}. Results show that the empirical deepest point becomes more accurate and stable as the sample size increases. In all considered scenarios, both the spread of the boxplots and the mean geodesic error decrease from $n=50$ to $n=250$. Moreover, for fixed $\kappa$, the error increases with $\sigma$, whereas for fixed $\sigma$, it decreases as $\kappa$ increases. Hence, the estimator performs better in more concentrated and less dispersed settings, which is consistent with the asymptotic behavior of the empirical deepest point.

\begin{figure}[p]
\centering

\begin{center}
\textbf{Linear contamination}\\[0.4em]
\safeimg[width=0.55\textwidth]{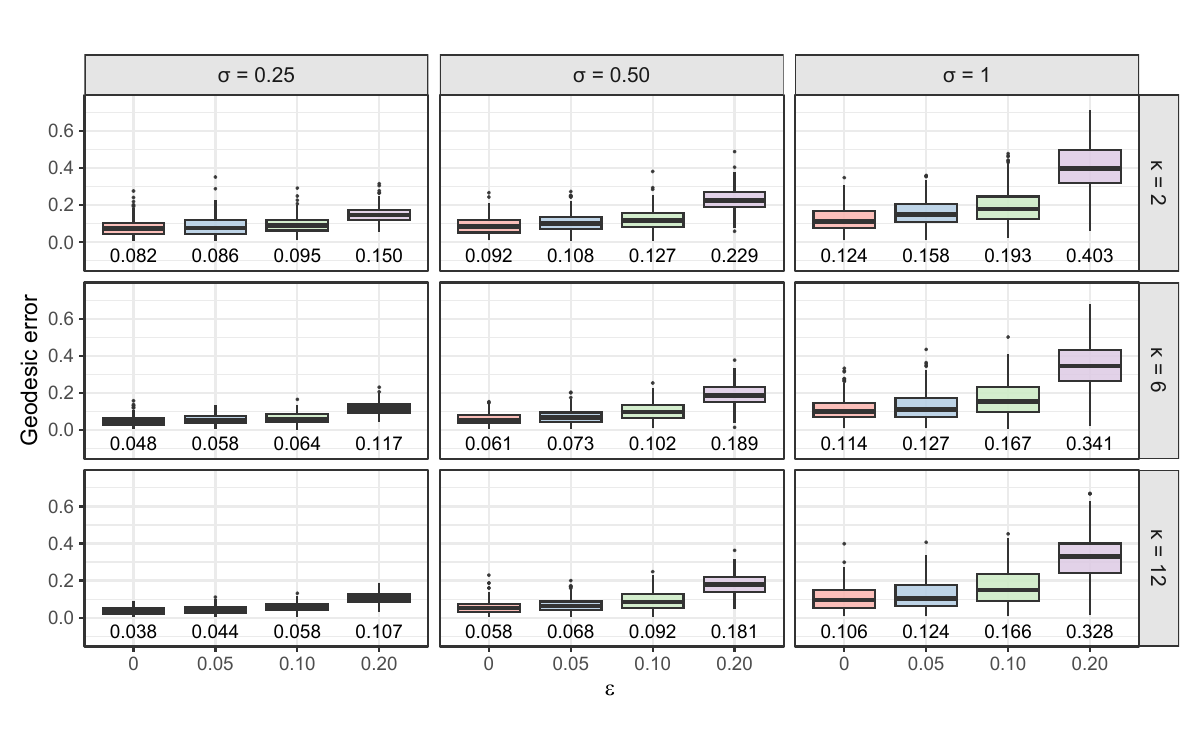}\\[1.2em]
\textbf{Angular contamination}\\[0.4em]
\safeimg[width=0.55\textwidth]{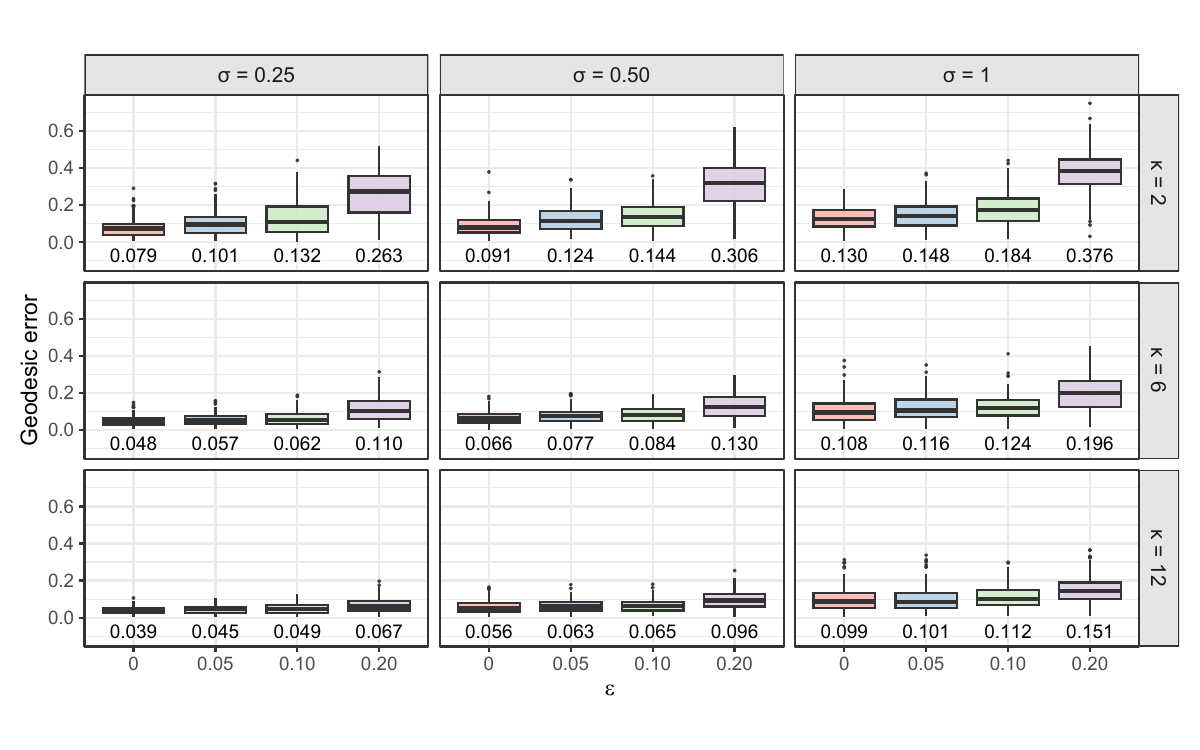}\\[1.2em]
\textbf{Joint contamination}\\[0.4em]
\safeimg[width=0.55\textwidth]{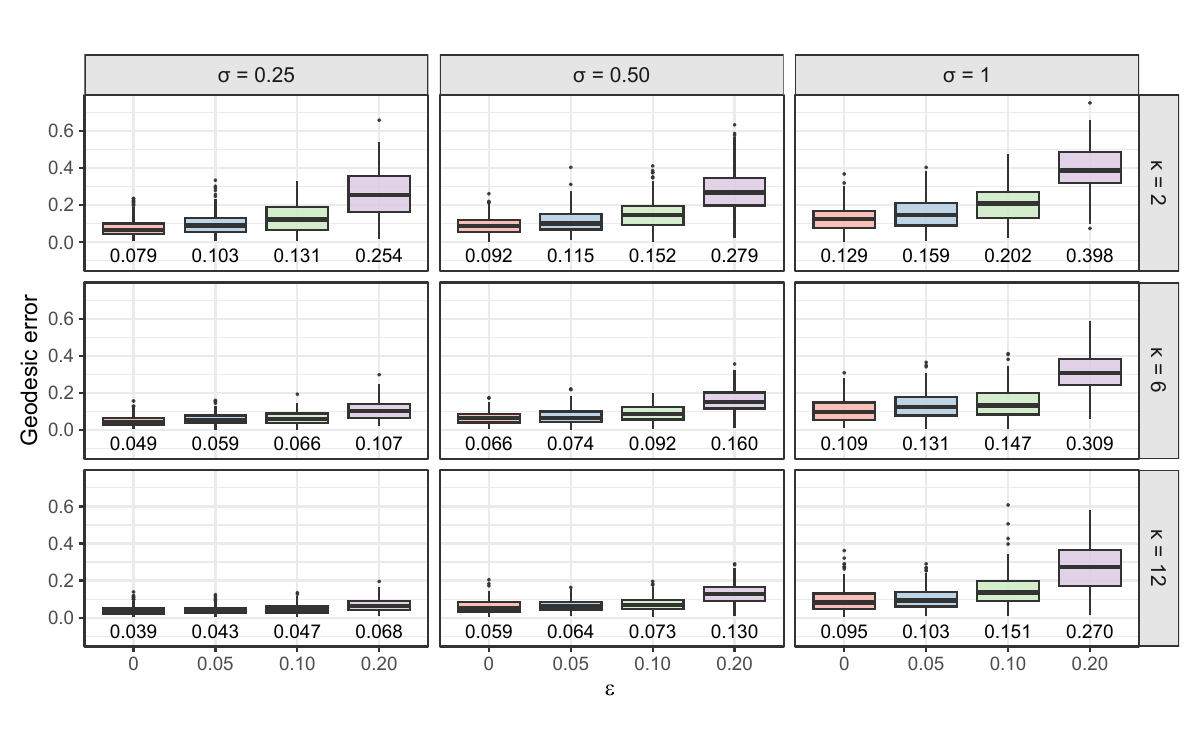}
\end{center}

\vspace{-3em}
\caption{\small Robustness study for $n=100$ based on squared geodesic error. In each panel, rows correspond to $\kappa \in \{2,6,12\}$, columns correspond to $\sigma \in \{0.25,0.50,1\}$, and the horizontal axis reports the contamination level $\varepsilon$.}
\label{fig:robustness}
\end{figure}

To assess robustness, the same empirical distributions used in the location estimation study were considered, with identical sample parameter configurations $(\kappa,\sigma)$ and sample size $n=100$, with angular component $\Theta\sim\vM(\mu_\theta,\kappa)$ and linear component $H\sim N(\mu_h,\sigma^2)$, and introduced contamination through
\[
P_\varepsilon=(1-\varepsilon)P_0+\varepsilon Q,
\]
where $\varepsilon\in\{0,0.05,0.10,0.20\}$. Three contamination schemes were examined: linear contamination, with $\Theta^*\sim\vM(\mu_\theta,\kappa)$ and $H^*\sim N(\mu_h+4\sigma,\sigma^2)$; angular contamination, with $\Theta^*\sim\vM(\mu_\theta+\pi,20)$ and $H^*\sim N(\mu_h,\sigma^2)$; and joint contamination, with $\Theta^*\sim\vM(\mu_\theta+\pi,20)$ and $H^*\sim N(\mu_h+4\sigma,\sigma^2)$. For each sample, robustness was evaluated through the geodesic error of the empirical deepest point relative to the deepest point of the uncontaminated model $P_0$. The resulting boxplots of geodesic errors for $r=1,\dots,R$ ($R=200$) and the mean geodesic errors are provided in Figure~\ref{fig:robustness}.

Overall, the error tends to increase with the contamination level $\varepsilon$, confirming the expected degradation of the estimator as the proportion of contaminated observations grows. This effect is rather limited when the linear dispersion is small, but it becomes more pronounced for larger values of $\sigma$. A systematic effect of the concentration parameter $\kappa$ is also visible: for fixed $\sigma$ and $\varepsilon$, larger values of $\kappa$ generally yield smaller geodesic errors (with smaller variability), indicating improved stability of the estimator when the angular component is more concentrated around the target. Among the three contamination schemes, the most severe deterioration is observed under joint contamination, which perturbs both components simultaneously, whereas linear and angular contamination produce milder increases in error.

\subsection{Supervised classification}\label{sec:classification}

Classification has been one of the most successful applications of statistical depth in the last years, for multivariate, functional and directional data. Here, the maximum depth classifier \citep{ghosh2005} is considered. To the best of our knowledge, depth-based classification has not yet been considered for cylindrical data. This section shows that the maximum-depth principle extends naturally to cylindrical data when depth is defined intrinsically on the cylinder.

Consider a two-class classification problem where independent random samples $W_{1i}$, $i=1,\dots,n_1$ and $W_{2i}$, $i=1,\dots,n_2$, respectively, come from distributions $P_1$ and $P_2$ on the lateral surface of the cylinder, and one is given the task to classify a point $w$ as arising from $P_1$ (``population 1'') or from $P_2$ (``population 2''). Denoting as $P_{\ell n_\ell}$ the empirical distribution associated with $W_{\ell i}$, $i=1,\dots,n_\ell$ ($\ell=1,2$), the maximum depth classifier associated with a depth function $D$ classifies $w$ into population 1 if $D(w;P_{1n_1})>D(w;P_{2n_2})$, and population 2 otherwise. When $D(w;P_{1n_1})=D(w;P_{2n_2})$, the classification decision is based on the flip of a fair coin. To investigate the finite-sample performances of such classifier, the following three distributional setups were considered:
\begin{itemize}
\item Setup A involves two unimodal classes differing through the modal location only. More precisely, the first class is generated from $P_1:\ \Theta\sim\vM(0,6),\ H\sim N(0,0.5)$, whereas the second class is generated from $P_2:\ \Theta\sim\vM(\pi/2,6),\ H\sim N(1,0.5)$.
\item Setup B considers two unimodal classes differing through both location and concentration/dispersion. Specifically, $P_1:\ \Theta\sim\vM(0,9),\ H\sim N(1,1)$, and $P_2:\ \Theta\sim\vM(\pi/2,3),\ H\sim N(1,0.5)$.
\item Setup C contrasts a unimodal class with a bimodal one. The unimodal class is generated from $P_1:\ \Theta\sim\vM(\pi,6),\ H\sim N(0,0.25)$, whereas the bimodal class is generated from the symmetric mixture $P_2:\ \Theta\sim\tfrac12\vM(\pi/2,10)+\tfrac12\vM(3\pi/2,10)$, and $H\sim\tfrac12N(-1.1,0.25)+\tfrac12N(1.1,0.25)$.
\end{itemize}
For each setup, $R=500$ independent training samples of size $n_{\mathrm{train}}=500$ and test samples of size $n_{\mathrm{test}}=200$ were generated from the two classes, and classification is evaluated through the misclassification error rate $\mathrm{err}=N_r(\Dg)/n_{\mathrm{test}}$, where $N_r(\Dg)$ is the number of observations in the $r$th test sample that were misclassified by the maximum depth classifier associated with $\Dg$ when based on the $r$th training sample.

\begin{figure}
\centering
\safeimg[width=1\textwidth]{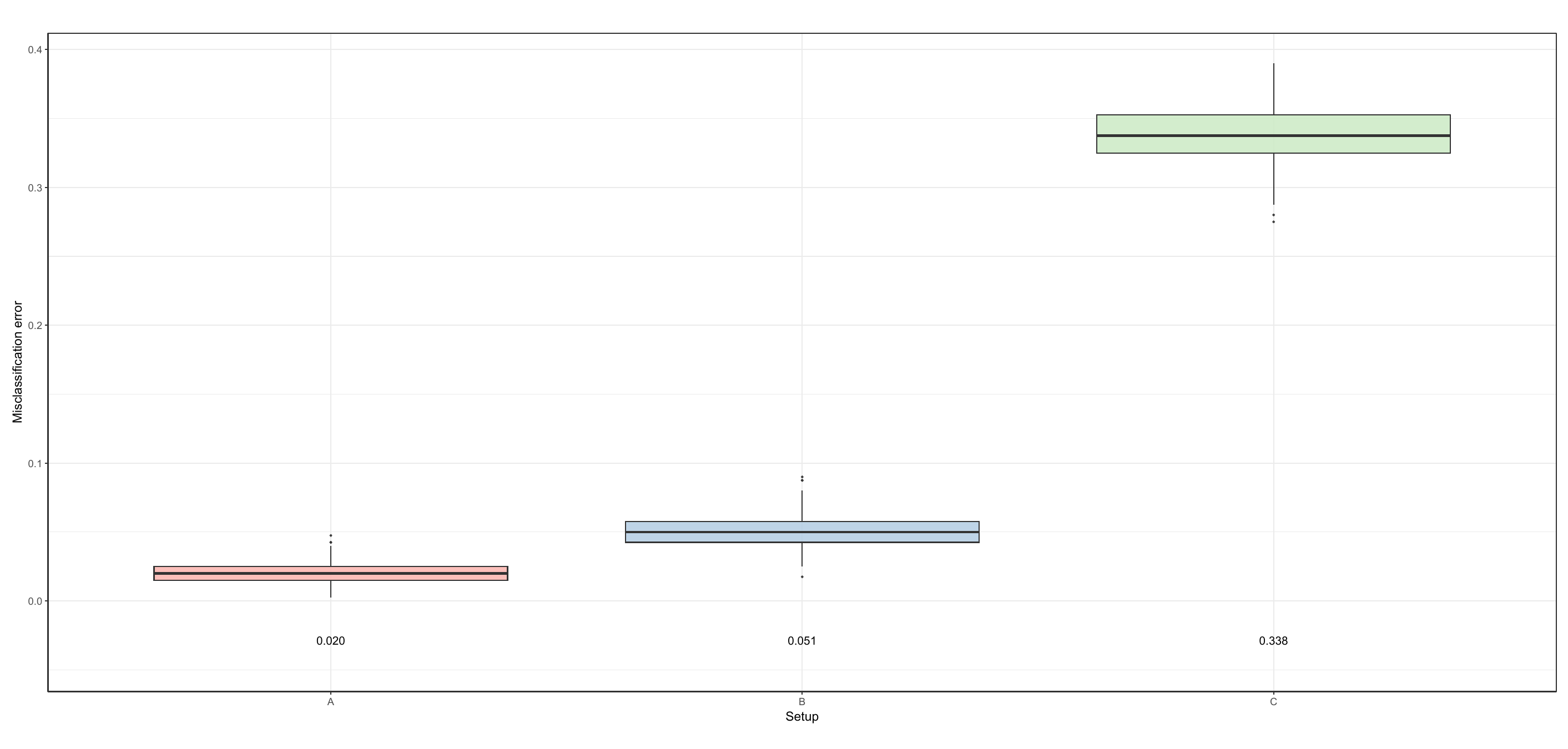}
\caption{Boxplots of the misclassification rates obtained from $R=500$ independent replications in three different distributional setups, for the maximum depth classifiers associated with $\Dg$. In each case, the corresponding mean misclassification rate is provided.}
\label{fig:classification}
\end{figure}

Figure~\ref{fig:classification} reports the boxplots of the resulting $R=500$ misclassification rates. Results indicate a clear ordering in classification difficulty across the three setups. Setup A yields the lowest misclassification error, Setup B shows a moderate one, and Setup C is by far the most challenging scenario. The progressive increase in both the location and spread of the boxplots indicates that the maximum depth classifier performs very well when the classes differ only through modal location, while discrimination becomes substantially harder when one class is bimodal.

\section{Real data examples}\label{sec:realdata}

In this section, the proposed depth is used to analyze three real data sets.

\subsection{Wind direction and temperature data}\label{sec:wind}

\begin{figure}
\centering
\safeimg[width=0.6\textwidth]{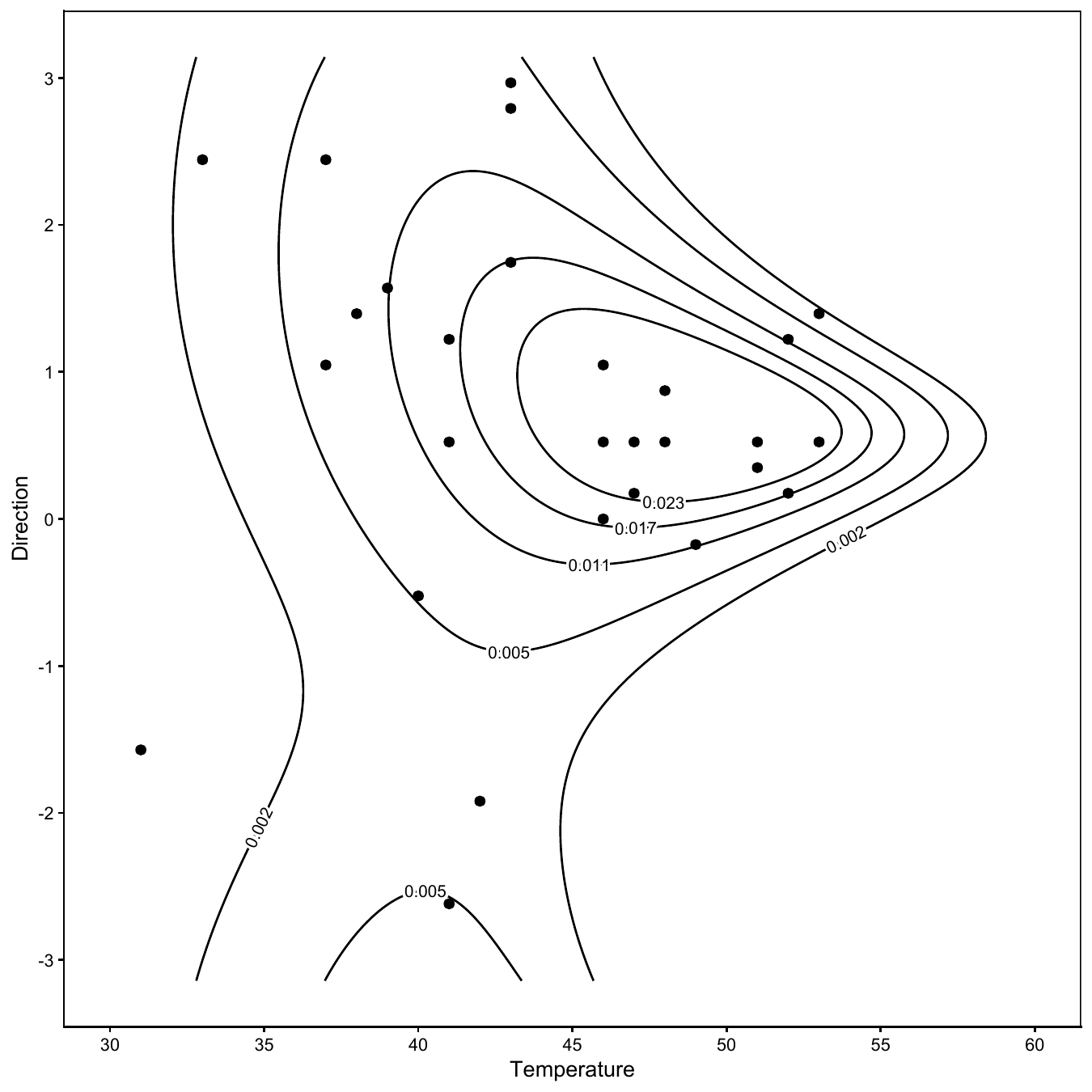}
\caption{Contour plot of the wind and temperature data (in lengths and radians), together with the fitted WeiSSVM density (a), and the corresponding geodesic distance depth contours (b). The deepest point is depicted through a black triangle. The data are plotted over $[30,60)\times[-\pi,\pi)$, with temperature indicated in Fahrenheit.}
\label{fig:wind}
\end{figure}

As first example, the original data set from \cite{mardia1978}, consisting of 28 measurements of wind direction and temperature at Kew during the period 1956--1960 is considered. The data are taken from Table 1 in \cite{mardia1978} and illustrated in panel (a) of Figure~\ref{fig:wind}, where the contour plot of the data (in lengths and radians), together with the fitted density is depicted as in \cite{abe2017}. In the work of \cite{mardia1978} the center (mean) of the distribution is located at $(46.4,0.89)$. Panel (b) of Figure~\ref{fig:wind} reports the corresponding geodesic distance depth contours where the black triangle in the interior of all the contours denotes the deepest point at $(0.77,45.6)$ with depth value $0.47296$. Hence, the proposed depth seems to be able to capture well the dominant central structure of the data.

\subsection{Earthquake data in Campi Flegrei}\label{sec:earthquakes}

Campi Flegrei is one of the largest active calderas in the world, located north-west of Naples, Italy. It has exhibited several episodes of seismic unrest since historical times, characterised by numerous shallow earthquakes and significant ground uplift, often reaching several centimetres or even metres within each bradyseismic cycle. The seismic activity is generally of low magnitude; the largest event recorded during the 2024 unrest reached duration magnitude $M_d=4.4$ on 20 May 2024. The hypocentral depth is typically shallow, below 3 km, consistent with a source mechanism related to hydrothermal and volcanic processes within the caldera.

The data used in this example consist of magnitude and epicentre coordinates (latitude and longitude) for earthquakes recorded at Campi Flegrei during the period January--December 2024, obtained from the Italian Seismological Instrumental and Parametric Data-Base (ISIDe), provided by the Istituto Nazionale di Geofisica e Vulcanologia (INGV). The total number of observations is $n=112$. The linear component of the cylindrical representation is the earthquake magnitude. The angular component is constructed from the sequence of epicentre locations. Specifically, for two consecutive events, the angle is defined as the forward azimuth from epicentre $i$ to epicentre $i+1$. More precisely, if $(\phi_i,\lambda_i)$ and $(\phi_{i+1},\lambda_{i+1})$ denote the geographic coordinates of two consecutive earthquakes, we compute the forward azimuth
\[
\beta_i=\operatorname{atan2}\bigl(\sin(\Delta\lambda)\cos\phi_{i+1},\ \cos\phi_i\sin\phi_{i+1}-\sin\phi_i\cos\phi_{i+1}\cos(\Delta\lambda)\bigr),
\]
where $\Delta\lambda=\lambda_{i+1}-\lambda_i$. The angular variable is then defined as $\theta_i=(\beta_i+2\pi)\bmod 2\pi$. Hence, each observation describes the direction of migration of the seismic activity and the event intensity. The last observation in the ordered sequence has no subsequent epicentre and is therefore excluded from the analyses.

\begin{figure}[h!]%
    \centering
    \safeimg[width=0.45\textwidth]{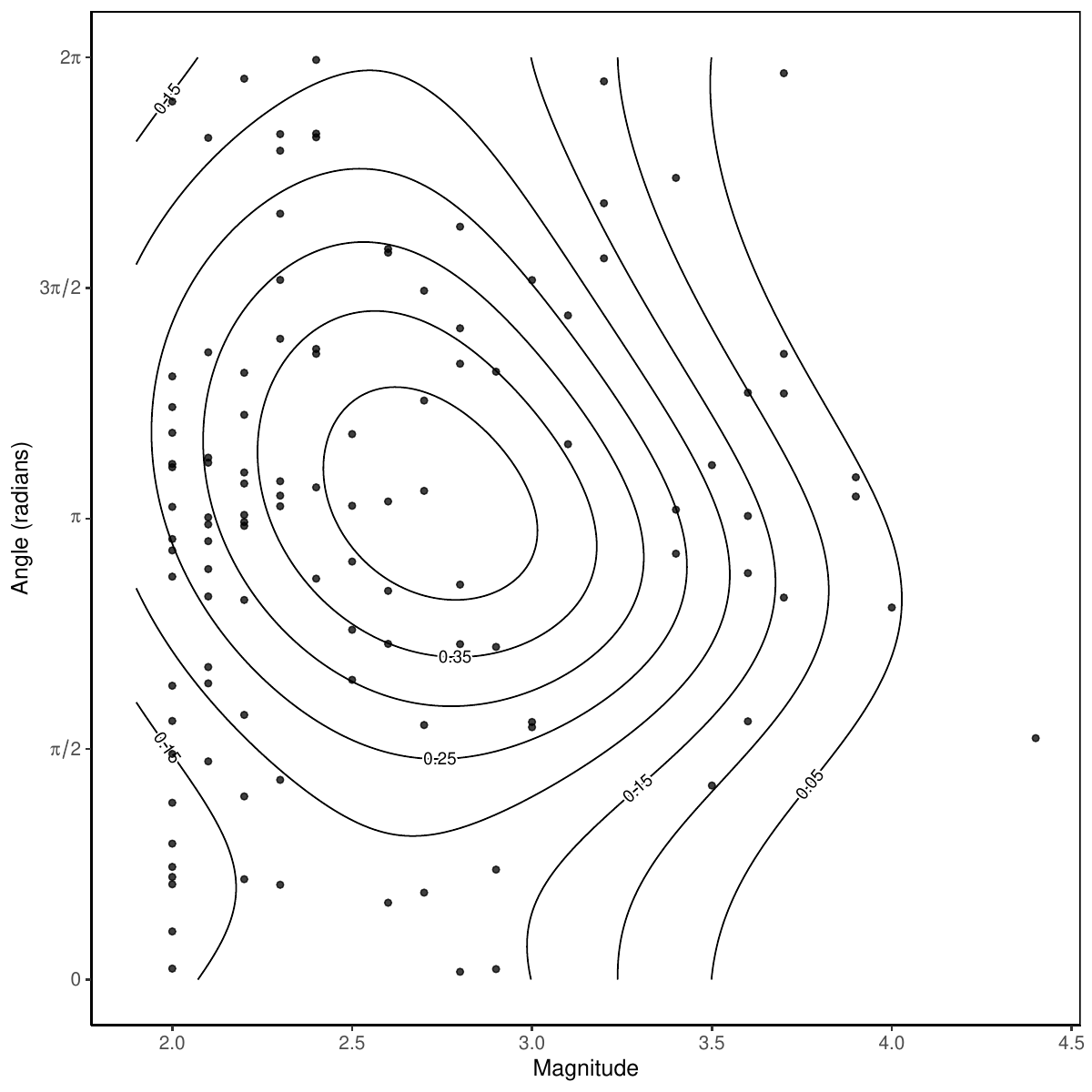}%
    \qquad
    \safeimg[width=0.45\textwidth]{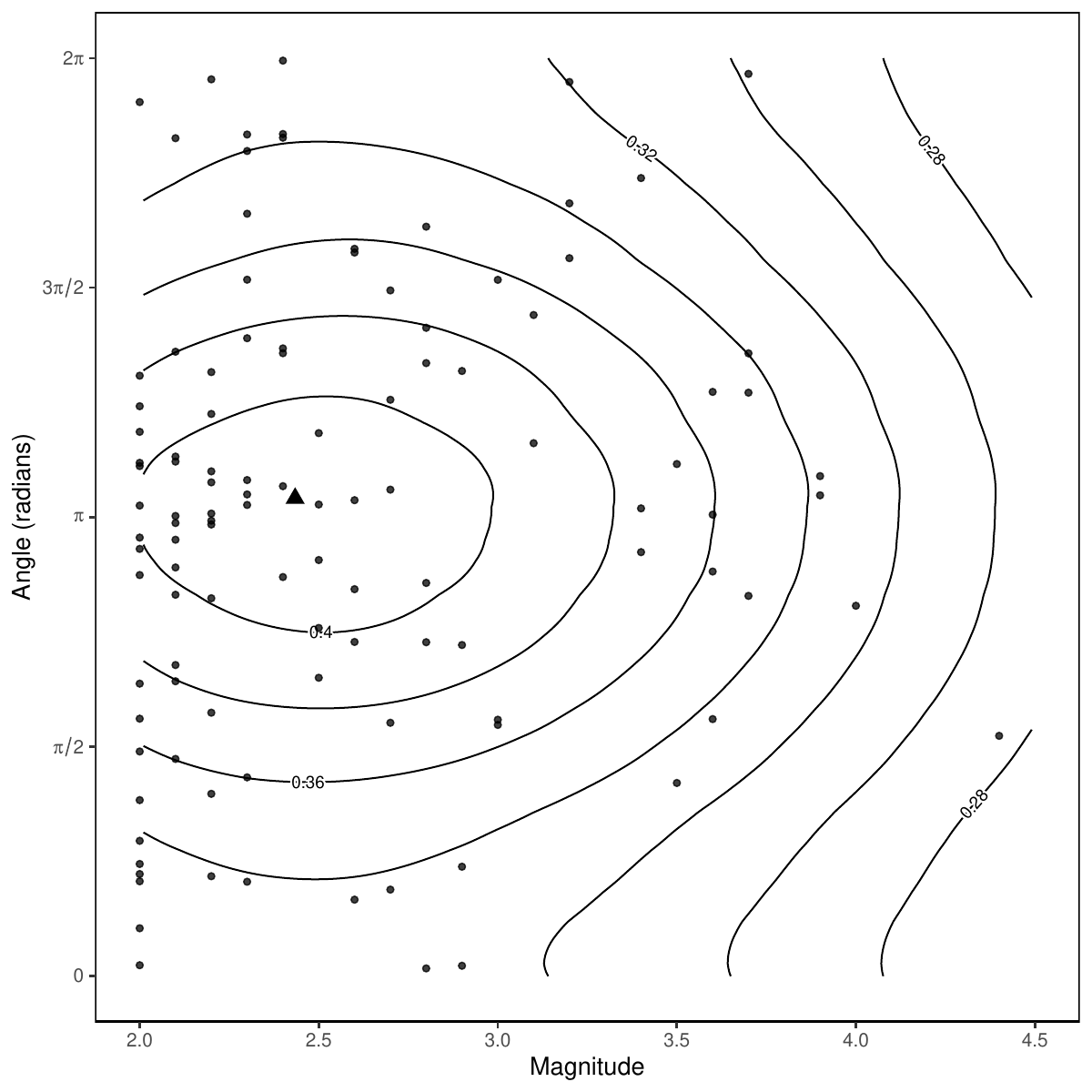}%
    \caption{\small Contour plot of the earthquakes' magnitude and torsion angle (in Md and radians), together with the fitted WeiSSVM density (a), and the corresponding geodesic distance depth contours (b). The deepest point is depicted through a black triangle.}
    \label{fig:example2}%
\end{figure}

The contour plot of the data and the corresponding geodesic distance depth contours are depicted in Figure~\ref{fig:example2}. The proposed depth identifies a dominant central structure in the cylindrical sample, with the deepest point located at a direction consistent with the prevailing north-eastward migration of seismicity toward the Pozzuoli port area, at a magnitude level representative of the bulk of the recorded events.

\subsection{Hurricanes}\label{sec:hurricanes}

As a third illustrative example, two Atlantic hurricanes from the 2017 season are considered, namely Irma and Jose, rated as Category 5 and Category 4, respectively, according to the Saffir--Simpson scale. This way a binary classification problem is then obtained, since they differ in wind intensity while sharing a similar geographical region of development. The data were obtained from the official HURDAT2 archive released by the National Hurricane Center (NOAA), which provides best-track information for Atlantic tropical cyclones at 6-hour intervals, including date and time (UTC), latitude, longitude and maximum sustained wind speed.

The linear component is the maximum sustained wind speed $v_t$, measured in knots. The angular component is obtained from the direction of motion of the cyclone along the best-track trajectory. Specifically, if $(\phi_t,\lambda_t)$ and $(\phi_{t+1},\lambda_{t+1})$ denote two consecutive geographic positions, the corresponding bearing angle is computed as the forward azimuth from time $t$ to time $t+1$, namely
\[
\beta_t=\operatorname{atan2}\bigl(\sin(\Delta\lambda)\cos\phi_{t+1},\ \cos\phi_t\sin\phi_{t+1}-\sin\phi_t\cos\phi_{t+1}\cos(\Delta\lambda)\bigr),
\]
where $\Delta\lambda=\lambda_{t+1}-\lambda_t$. The angular variable is then defined as $\theta_t=(\beta_t+2\pi)\bmod2\pi$. Hence, each observation is represented by the cylindrical pair $(\theta_t,v_t)$, where $\theta_t$ describes the direction of motion of the hurricane and $v_t$ its wind intensity. Since the last observation of each storm has no subsequent geographic location, its bearing angle is undefined and it is excluded from the analysis.

\begin{figure}[h!]%
    \centering
    \safeimg[width=0.5\textwidth]{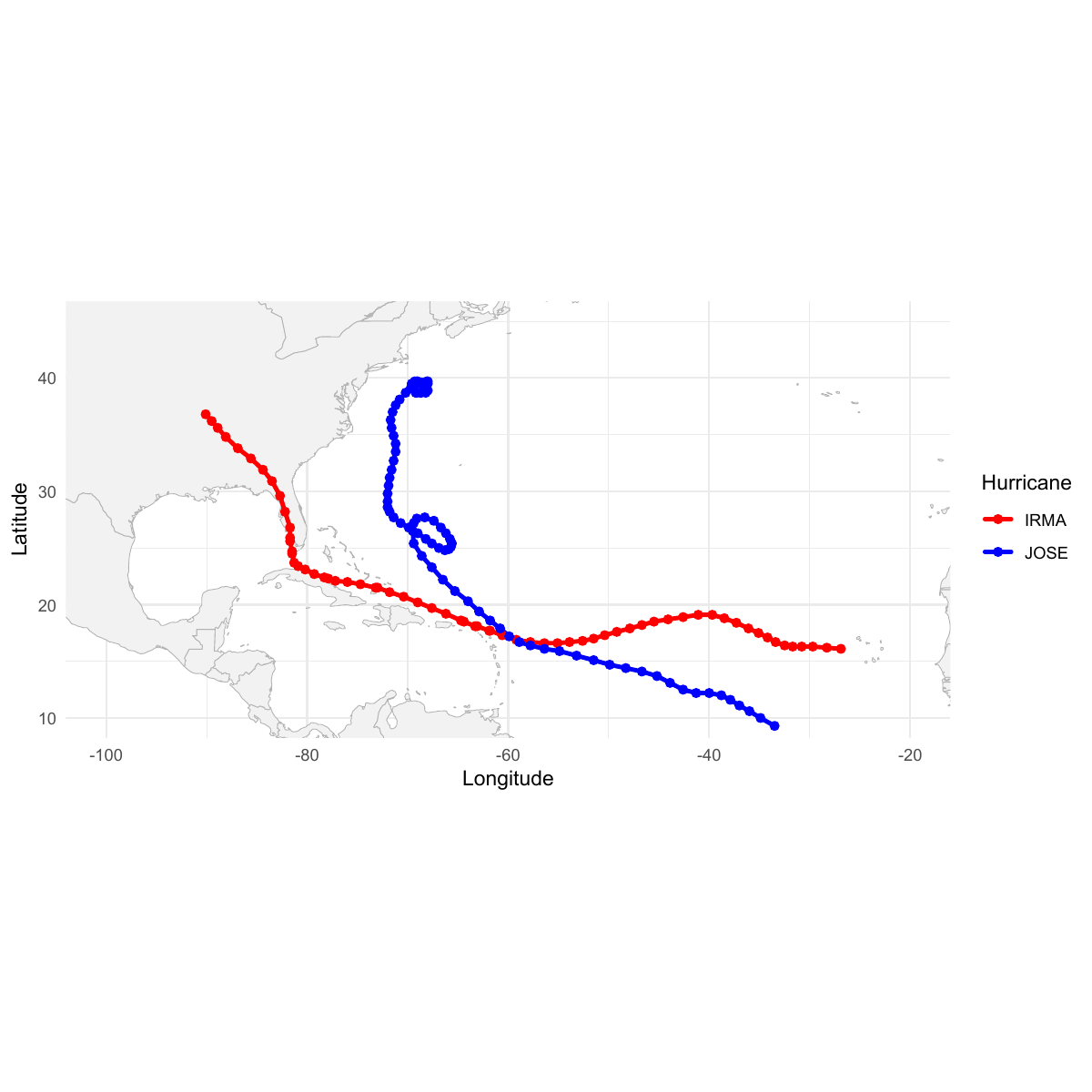}%
    \safeimg[width=0.5\textwidth]{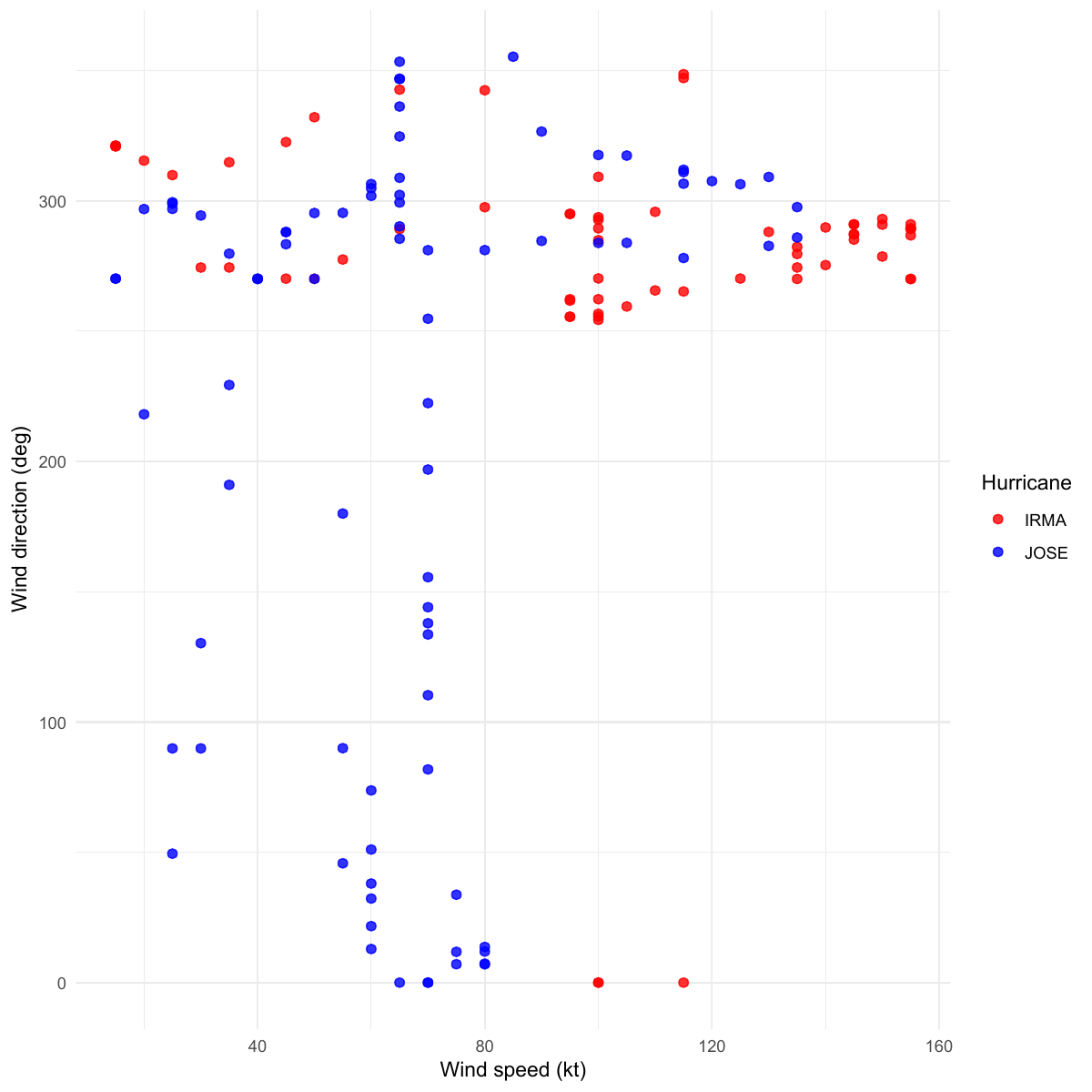}%
    \caption{\small Plot of the trajectories of the two hurricanes \textit{Irma} and \textit{Jose} and the scatterplot using the wind speed (knots) and the direction (degrees).}
    \label{fig:example3}%
\end{figure}

The resulting cylindrical sample is depicted in Figure~\ref{fig:example3}, panel (b), together with the trajectories of the two hurricanes in panel (a). As can be seen, the two storms exhibit partially overlapping angular components but differ substantially in wind speed, with Irma reaching higher sustained winds consistent with its Category 5 rating.

To evaluate the predictive performance of the proposed geodesic depth classifier, the sample was randomly split into a training set and a test set. Specifically, $70\%$ of the observations were allocated to the training set, which is used to compute the empirical geodesic depth for each hurricane class with respect to each class-specific empirical distribution. The remaining $30\%$ of observations form the test set. For each test observation, the geodesic depth is computed with respect to the empirical distribution of the training observations from Irma and from Jose, respectively, and then assigned to the class yielding the larger empirical depth. The overall misclassification error, defined as the proportion of test observations erroneously classified, equals $0.22$.

\section{Discussion}\label{sec:discussion}

This paper introduces a geodesic distance depth specifically designed for cylindrical data, that is, for observations taking values on the manifold $S^1\times\R$. Unlike extrinsic approaches based on Euclidean embeddings, the proposed construction is formulated directly in terms of the intrinsic cylindrical geometry, and therefore avoids artificial discontinuities induced by the angular cut and distortions due to ambient-space representations.

The proposed depth is obtained through a distance-based construction. This leads to a notion of centrality that is simple to interpret: points are deep when they are, on average, geodesically close to the data, and shallow when they are geodesically remote. Within this framework, the depth satisfies natural cylindrical analogues of the usual depth requirements, including invariance under cylinder isometries, maximality at the intrinsic center, monotonicity from the deepest point under suitable convexity conditions, and vanishing at infinity in the linear component.

From a statistical perspective, the sample version of the depth inherits a number of desirable properties. In particular, the empirical depth is consistent on compact sets, its pointwise asymptotic distribution can be derived by standard arguments, and the associated deepest point enjoys robustness properties comparable to those of median-type procedures. These results support the use of the proposed depth as a principled tool for nonparametric inference on cylindrical spaces.

The simulation studies further highlight the practical potential of the method. For location estimation, the empirical deepest point becomes increasingly accurate and stable as the sample size grows, while preserving a good degree of robustness under angular, linear, and joint contamination. For supervised classification, the maximum-depth rule provides a natural and effective classifier on the cylinder, with performance that reflects the geometric separation between the competing classes. The real-data analyses confirm that the method is flexible enough to handle different scientific contexts.

Several directions remain open for future research. First, it would be of interest to develop additional depth-based procedures on the cylinder, including two-sample tests, clustering methods, and rank-based inference. Second, one may investigate extensions to more general manifolds with periodic and linear components, such as toroidal-linear or sphere-linear spaces. Third, further work is needed on computational aspects for large samples and on alternative geodesic depth constructions tailored to multimodal cylindrical distributions.

\section*{Data availability}
The data used in Section~\ref{sec:wind} are taken from Table~1 in Mardia and Sutton \cite{mardia1978}, while the data used in Sections~\ref{sec:earthquakes} and~\ref{sec:hurricanes} are openly available at \texttt{https://terremoti.ingv.it/} and \texttt{https://www.nhc.noaa.gov/data/}, respectively.

\bibliographystyle{apalike}
\bibliography{bibliography}

\end{document}